# A Unified Framework for Viscosity from Dual Molecular Mechanisms.

Songjie Zheng[1], Bo Peng[1,2,*], Qi Ou[1,2,*]

[1]Basic Research Department, SINOPEC Research Institute of Petroleum Processing Co., Ltd., Beijing 100083, People’s Republic of China

[2]State Key Laboratory of Petroleum Molecular & Process Engineering, SINOPEC Research Institute of Petroleum Processing Co., Ltd., Beijing 100083, People’s Republic of China

**ABSTRACT**. Viscosity has traditionally been described by distinct models for different states of matter, obscuring a common microscopic origin and limiting predictive transferability across regimes. Here we develop a unified theoretical framework in which viscosity emerges from the interplay between momentum transport and intermolecular interactions. Starting from momentum conservation and the Reynolds transport theorem, we derive a closed-form viscosity relation governed by four intrinsic molecular quantities: mass, van der Waals diameter, number density, and flow activation energy. The theory continuously connects dilute and condensed regimes and recovers the classical gas and liquid viscosity laws as limiting cases. Within this framework, we have successfully elucidated the non-monotonic temperature dependence of viscosity in supercritical fluids, clarified the microscopic origin of shear-thinning in non-Newtonian fluids, and predicted the nonlinear viscosity behavior of multicomponent mixtures. These results establish a common microscopic basis for viscosity across states of matter and provide a predictive framework beyond regime-specific empirical descriptions.

## I. INTRODUCTION.

Viscosity, the resistance of matter to flow, is a universal property spanning dilute gases to condensed phases and supercritical fluids[1-5]. Yet, a coherent theoretical description of viscosity remains elusive. Conventional theories attribute gas viscosity to momentum transport by molecular motion[6,7], whereas condensed-phase viscosity is described by thermally activated rearrangements driven by intermolecular interactions[8-10], which entrenched distinct theoretical treatments for gases, liquids, and solids.

Viscosity originates from the coupled effects of momentum transport and intermolecular interactions, yet existing theories generally treat them as independent mechanisms, leading to fragmented descriptions across different states of matter. The reversal of temperature–viscosity trends between gases and condensed phases[6-10] and continuous crossovers in complex fluids[3] highlight this limitation. Current models based on entropy, free volume, or dynamic correlations rely largely on empirical mappings, while phenomenological rheological models[11-14], mixture rules[15,16], and molecular approaches[17-20] lack a unified microscopic connection between intermolecular forces, structural rearrangement, and momentum transport. Machine-learning methods offer improved predictive accuracy but largely act as black box tools without explicit physical meaning[21-26]. Establishing a conservation-based framework that unifies these microscopic processes remains a fundamental challenge.

Here we revisit viscosity from the perspective of momentum conservation as the underlying principle. Based on momentum conservation expressed through Reynolds transport theorem, we attribute viscosity to the spatiotemporal coupling between momentum diffusion and intermolecular interactions, and thereby remove artificial distinctions between states of matter and provide a unified description applicable to gases, liquids, and supercritical fluids. We further reveal a common microscopic origin of flow activation and vaporization with quantified parameters, and elucidate how different types of interactions contribute to the flow activation enthalpy. Within this framework, classical theories including kinetic theory for gases and activated-state descriptions for liquids are recovered from a single governing relation under appropriate conditions. The resulting formulation establishes a predictive link from microscopic principles to macroscopic rheology through intrinsic molecular parameters: molecular mass, diameter, number density, flow activation energy (the energy required for a structural unit to escape from its equilibrium site into an imaginary adjacent vacant site)[27]. Because the model is built on physically measurable/computable quantities, it inherently possesses the generality and extrapolative capability that purely data-driven models usually lack. It thus provides a unified microscopic basis for interpreting complex fluids, enabling a complete pathway for physically grounded viscosity prediction and property-guided design of flow behavior.

## II. METHODS

*A unified viscosity model* — Both intermolecular interactions and molecular migration across control surfaces can induce momentum changes within a control body[17]. Based on the Reynolds transport framework, the mechanical balance emerging from the competition between interaction-induced stress and transport-induced momentum flux under incompressible and hydrostatic conditions can be expressed as (Supplementary S1[28])

$$\int_{\partial V(t)} \boldsymbol{\tau} dS = \int_{V(t)} \partial(\rho \mathbf{u})/\partial t \, dV + \int_{\partial V(t)} \rho \mathbf{u} (\mathbf{u} \cdot \mathbf{n}) dS \tag{1}$$

where $\boldsymbol{\tau}$, $V$, $\rho$ and $\mathbf{u}$ are the deviatoric stress tensor, volume of the control body, fluid density, and velocity field, respectively, and $\mathbf{n}$ the outward normal vector on the control surface $S$. The first term on the right represents the local rate of momentum change within the control body driven by intermolecular interactions, and the second term denotes momentum flux induced by convection, with relevant physical quantities defined and illustrated in Fig. 1a. Thus, the emergence of shear stress fields in the system arises fundamentally from the coupling between intermolecular interactions and momentum transport across the interface of control body[29].

*Contact author: pengbo.ripp@sinopec.com; ouqi.ripp@sinopec.com

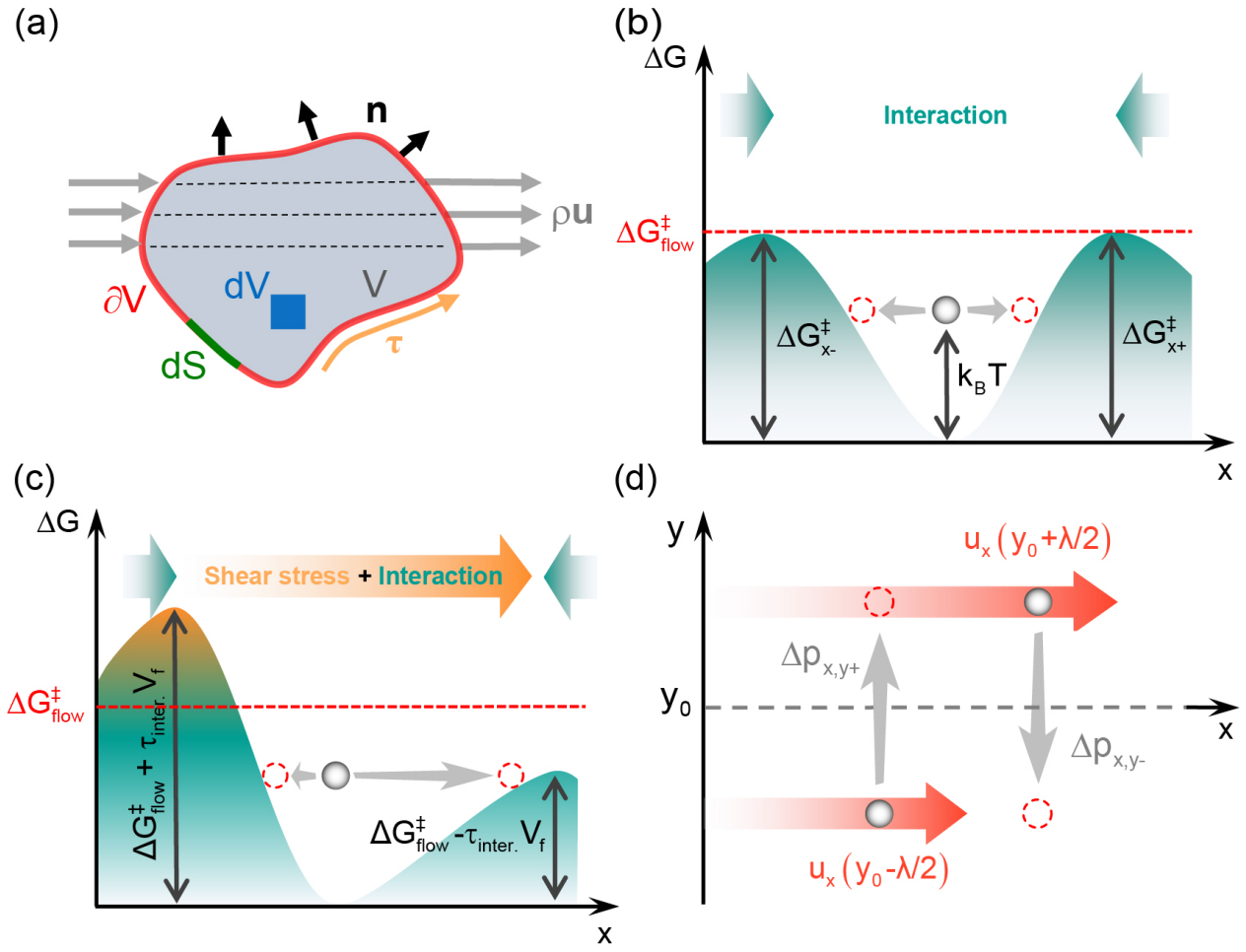

FIG. 1. (a) Schematic of momentum conservation from a control-body perspective. (b) Symmetry of molecular migration barriers at equilibrium. In the absence of external shear stress, the migration barriers along the $\pm x$ directions are identical, $\Delta G^{\ddagger}_{x+} = \Delta G^{\ddagger}_{x-} = \Delta G^{\ddagger}_{\text{flow}}$, and the projections of thermal motion are symmetric. (c) Shear-induced asymmetric deformation of the energy landscape. The applied shear stress breaks the barrier symmetry, $\Delta G^{\ddagger}_{\text{flow},x\pm} = \Delta G^{\ddagger}_{\text{flow}} \mp \tau_{\text{inter}}V_{\text{f}}$, giving rise to a longitudinal velocity difference and driving macroscopic viscous flow. (d) Microscopic mechanism of interfacial momentum transport. Molecules crossing the interface between adjacent layers (at $y_0+\lambda/2$ and $y_0-\lambda/2$) via thermal motion carry a momentum difference $\Delta p_{x,y\pm}$, which is converted into a viscous contribution through the macroscopic velocity gradient.

In a macroscopic equilibrated system, molecular thermal motion is statistically symmetric (Fig. 1b). Applied shear stress renders the migration energy landscape asymmetric (Fig. 1c). Within Eyring’s theory[27], the resulting asymmetry in forward and backward activation barriers produces a finite velocity gradient, leading to an interaction-mediated viscosity contribution (Supplementary S2[28]). Molecular transport across an interface transfers momentum between adjacent layers (Fig. 1d). Each crossing molecule carries a momentum difference proportional to the velocity gradient, giving rise to a transport-induced contribution to viscosity (Supplementary S3[28]). By coupling the intermolecular-interaction contribution with the momentum-transport contribution, and incorporating the collision-integral correction proposed by Neufeld *et al.*[30], the dynamic viscosity can be expressed in a general form,

$$\eta = \frac{\tau_{\text{inter}}}{\nu_0 \sinh\left(\tau_{\text{inter}}V_{\text{f}}/k_{\text{B}}T\right)} \exp\left(\frac{\Delta G^{\ddagger}_{\text{flow}}}{k_{\text{B}}T}\right) + \frac{\sqrt{mk_{\text{B}}T}}{\pi^{3/2}d^2\Omega^{(2,2)*}} \tag{2}$$

where $\tau_{\text{inter}}$ is the shear stress generated by the intermolecular interactions, $\Delta G^{\ddagger}_{\text{flow}}$ the flow activation energy, $\nu_0$, $V_{\text{f}}$, $k_{\text{B}}$, $T$, $d$, and $m$ denote the thermal attempt frequency, free volume, Boltzmann constant, thermodynamic temperature, molecular diameter and mass, respectively, and $\Omega^{(2,2)*}$ is the reduced second-order collision integral[30,31](Supplementary S4[28]). The flow activation energy characterizes the free-energy barrier associated with molecular migration

$$\Delta G^{\ddagger}_{\text{flow}} = \Delta H^{\ddagger}_{\text{flow}}(\alpha, U) - T\Delta S^{\ddagger}_{\text{flow}} \tag{3}$$

where $\Delta H^{\ddagger}_{\text{flow}}$ is the flow activation enthalpy (Supplementary S5[28]), governed by the degree of network rearrangement ($\alpha$) and the intermolecular interaction energy ($U$); $\Delta S^{\ddagger}_{\text{flow}}$ is the flow activation entropy (Supplementary S6[28]), which reflects the acquired entropy associated with molecular migration and shares the same physical origin as the entropy of vaporization, $\Delta S_{\text{vap}}$, with their difference arising primarily from the spatial dimensionality of the released degrees of freedom[32](Fig. 2a, b). From this homology between vaporization and flow activation entropies, we obtain

$$\Delta S^{\ddagger}_{\text{flow}} = \xi(\theta)\Delta S_{\text{vap}} \tag{4}$$

where $\xi$ is the correlation function between vaporization and flow activation entropy.

$$\xi(\theta) = \left[1-(1-\theta)\exp\left(-AR^*/AR_0^*\right)\right]/3 \tag{5}$$

here $AR^*$ and $AR*\ 0$ are the molecular aspect ratio and the correspondent characteristic scale, $\theta$ the fraction of rotational entropy within the vaporization entropy, which increases with H-bond network density. For homologous organic chains, $AR^*$ and $AR_0^*$ can be characterized by using the carbon numbers $n(C)$ and the characteristic number $n_0(C)$, allowing $\theta$ and $AR_0^*$ to be extracted from experiment[33] (Fig. 2c). The parameters $\alpha$ and $\theta$ are interpreted as the collective rearrangement of intermolecular interaction networks and the fraction of rotational entropy contributing to flow activation, respectively. For isotropic dispersion interactions, $\alpha$ and $\theta$ vanish (e.g., n-alkanes with $\alpha = \theta = 0$). For systems involving directional interactions, $\alpha$ and $\theta$ serve as physically constrained parameters determined by the extent of interaction network development, with $0 \leq \alpha, \theta \leq 1$.

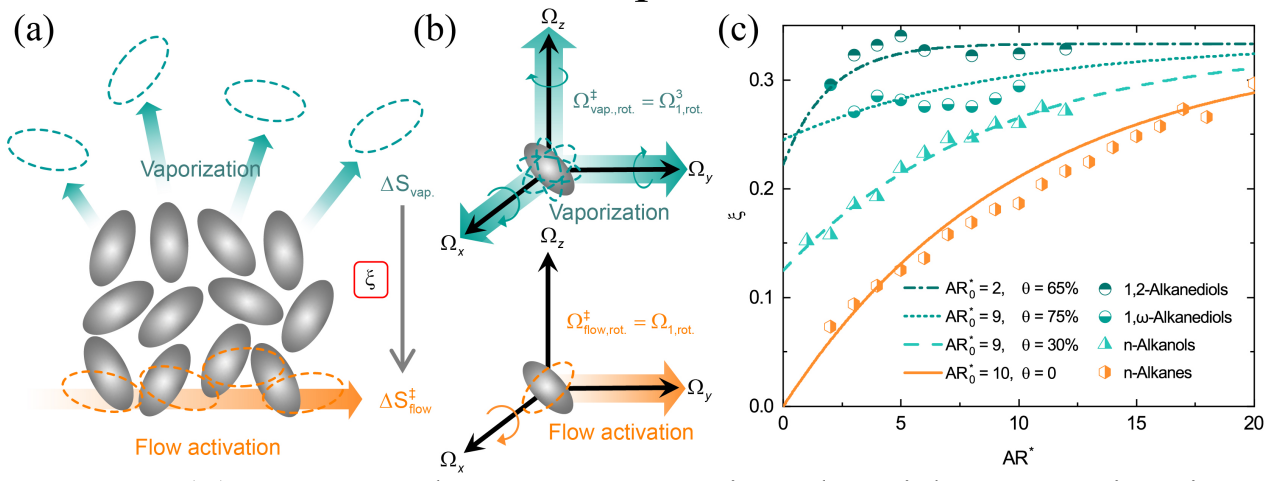

FIG.2. (a) State changes associated with vaporization (complete detachment) and flow activation (localized escape). (b) Dimensional decomposition of rotational entropy contributions $\Omega^{\ddagger}_{\text{vap,rot}}$. Top: vaporization requires the release of rotational degrees of freedom in three dimensions, $\Omega^{\ddagger}_{\text{vap,rot}} = \Omega^{3}_{1,\text{rot}}$. Bottom: flow activation involves the release of rotational freedom in a single

*Contact author: pengbo.ripp@sinopec.com; ouqi.ripp@sinopec.com

dimension, $\Omega^{\ddagger}_{\text{flow,rot}} = \Omega_{1,\text{rot}}$. (c) Quantitative correlation between the parameter $\xi$ and the aspect ratio ($AR^*$) of chain-like organic molecules. *n*-Alkanes, lacking H-bond networks, exhibit negligible rotational contributions ($\theta = 0$, $AR_0^* = 10$); whereas, *n*-alkanols with show moderate contributions ($\theta = 28\%$, $AR_0^* = 9$); and in *n*-alkanediols, rotational entropy dominates, with terminal diols stronger than vicinal diols ($\theta = 75\%$ vs. $\theta = 67\%$).

# III. RESULTS

## A. Cross-State universality

Classical viscosity models emerge as asymptotic limits of a unified framework governed by transport-interaction competition (TABLE I in Appendix). Noting that the thermal attempt frequency $\nu_0$ and the mean molecular speed $\bar{v}$ satisfy $\nu_0 = \sqrt{2}\pi d^2 n \bar{v}$, Eq. (2) can be simplified to

$$\eta = \frac{\sqrt{mk_{\text{B}}T}}{\pi^{3/2}d^2}\left[\frac{V}{V_{\text{f,eff}}}\frac{\pi}{4}\exp\left(\frac{\Delta G^{\ddagger}_{\text{flow}}}{k_{\text{B}}T}\right)+\frac{1}{\Omega^{(2,2)*}}\right] \tag{6}$$

where the effective free volume is defined as

$$V_{\text{f,eff}} = \left(k_{\text{B}}T/\tau_{\text{inter}}\right)\sinh\left(\tau_{\text{inter}}V_{\text{f}}/k_{\text{B}}T\right) \tag{7}$$

Eq. (6) provides a unified description of viscosity across gases, liquids, supercritical fluids, and solids undergoing diffusion creep, establishing a common theoretical basis for multistate viscosity.

For gases, $V \approx V_{\text{f}}$ and $\Delta G^{\ddagger}_{\text{flow}}/k_{\text{B}}T \ll 1$. From Eq. (7), the effective free volume increases with shear stress $\tau_{\text{inter}}$ ($V_{\text{f,eff}} \gg V_f$), causing the interaction term to decay rapidly. Consequently, viscosity of gas is dominated by momentum transport, reducing Eq. (6) to the Chapman-Enskog result

$$\eta \approx \eta_{\text{Trans}} = \sqrt{mk_{\text{B}}T}/\pi^{3/2}d^2\Omega^{(2,2)*} \tag{8}$$

Comparisons between experiment and calculation are shown in Fig. 3a. The dependence of the collision integral $\Omega^{(2,2)*}$ on intermolecular interactions is incorporated through the reduced temperature $T^* = T/(\varepsilon/k_{\text{B}})$. Using the correlation proposed by Neufeld *et al.* [30,31], the results for gas viscosity are shown in Fig. 3b. For Lennard-Jones potential systems, the potential wells ($\varepsilon$) were taken from literature values[30].

In condensed phases, $V \gg V_{\text{f,eff}}$ and $\Delta G^{\ddagger}_{\text{flow}}/k_{\text{B}}T \gg 1$, viscosity is therefore dominated by the interaction-mediated contribution, and Eq. (6) reduces to the Andrade form

$$\eta \approx \eta_{\text{Inter}} = \frac{1}{24\sqrt{2}}\left(\frac{h}{V_{\text{p}}}\right)\left(\frac{d}{\lambda_{\text{dB}}}\right)\left(\frac{V}{V_{\text{f, eff}}}\right)\exp\left(\frac{\Delta G^{\ddagger}_{\text{flow}}}{k_{\text{B}}T}\right) \tag{9}$$

here, $h$ and $V_{\text{p}}$ are Planck constant and close-packing volume, $\lambda_{\text{dB}}$ the de Broglie wavelength satisfying $h = \lambda_{\text{dB}}\sqrt{2\pi mk_{\text{B}}T}$. Comparisons between experiment and calculation are shown in Fig. 3c. For condensed phases dominated by isotropic dispersion interactions, $\alpha$ is set to zero, enabling parameter-free prediction of the flow activation enthalpy. For systems involving directional interactions (e.g., H-bonding and polar forces), Eq. (S18) is applied by releasing $\alpha$ within its physical bounds. The extracted values of $\alpha_{\text{h}}$ and $\alpha_{\text{p}}$ (Fig. 3d) are approximately 50%. Deviations arise due to directional interactions, which increase the effective collision integral in condensed phases, maintaining the validity of Eq. (9). In the diffusion-creep limit, Eq. (9) becomes equivalent to the Dorn relation, with the material-dependent prefactor emerging from the microscopic parameters of the present framework.

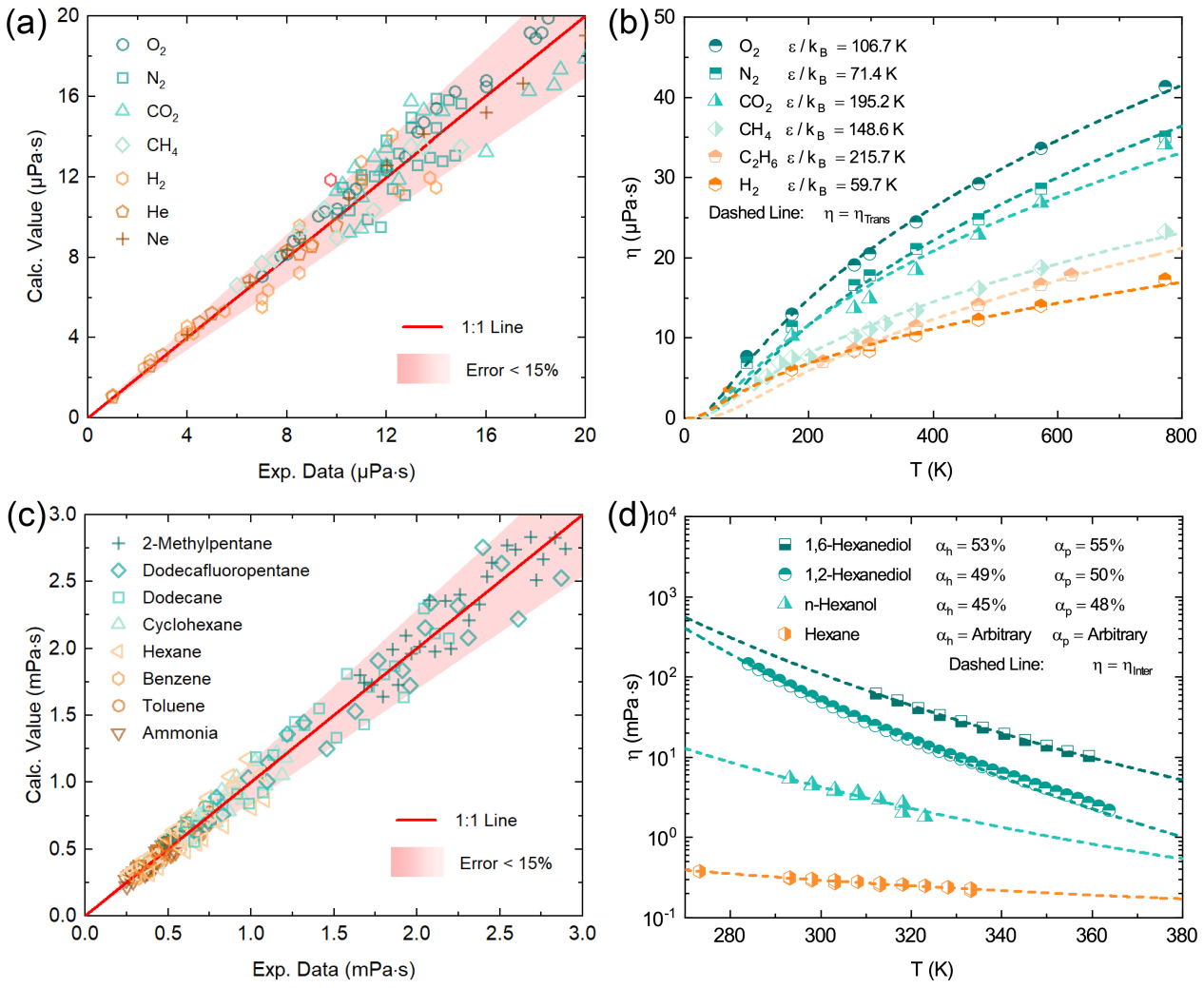

FIG.3. (a) Theory-experiment comparison of gas viscosities. (b) Temperature dependence of gas viscosity. (c) Theory-experiment comparison of viscosities for nonpolar and weakly polar fluids. (d) Liquid viscosity-temperature relations for *n*-hexane and strongly polar substances. The coefficients $\alpha_{\text{h}}$ and $\alpha_{\text{p}}$ quantify the relative contributions of H-bond and polar interaction network rearrangements during flow activation. Data from the NIST Standard Reference Database[33].

## B. Temperature dependence of viscosity

In subcritical systems, first-order phase transitions produce abrupt viscosity changes, and reversing its temperature dependence (markers in Fig. 4a). Condensed phases show decreasing viscosity with temperature[8,10], whereas gases exhibit a positive correlation[6,34]. One mechanism clearly dominates for subcritical systems, making empirical or semi-empirical relations adequate. Supercritical states, by contrast, display a continuous yet non-monotonic viscosity-temperature behavior as these systems evolve from liquid-like to gas-like behavior across the Widom line[3] (markers in Fig. 4b). Existing theoretical frameworks, which treat interaction-controlled and momentum-transport-controlled mechanisms as mutually exclusive, cannot capture this behavior and thus fail to describe viscosity in the supercritical regime. Both mechanisms exist and compete, with their relative contributions evolve continuously with temperature, leading to the insufficiency of conventional models.

*Contact author: pengbo.ripp@sinopec.com; ouqi.ripp@sinopec.com

Experimental viscosity data for nitrogen provide direct evidence of this microscopic competition. In subcritical states ($P < 3.40$ MPa or $T < 126.21$ K), gas-liquid phase transitions produce abrupt changes in viscosity as the dominant mechanism switches from the interaction-mediated contribution ($\eta_{\text{inter}}$) in liquid nitrogen to the momentum-transport contribution ($\eta_{\text{trans}}$) in gaseous nitrogen. In the supercritical regime, the disappearance of the phase boundary leads to a smooth evolution of viscosity, transitioning from interaction-dominated behavior at low temperatures to momentum-transport-dominated behavior at higher temperatures (solid lines in Fig. 4a). Our theoretical framework quantitatively reproduces this non-monotonic evolution across the entire temperature-pressure space (solid lines in Fig. 4b), providing a self-consistent, microscopically grounded description of viscosity across the full thermodynamic state space without presupposing a priori which mechanism dominates.

## C. Shear-thinning of non-Newtonian fluids

The apparent viscosity of non-Newtonian fluids decreases with increasing shear stress, reflecting shear-induced microstructural reorganization that reduces flow resistance. Based on Eq. (2), we derive a dynamic viscosity model that captures this shear-thinning behavior

$$\eta = \eta_0 \left(\tau/\tau_0\right)/\sinh\left(\tau/\tau_0\right) + \eta_\infty \tag{10}$$

where $\eta_0$ denotes the zero-shear viscosity,

$$\eta_0 = \left(k_{\text{B}}T/\nu_0 V_{\text{f}}\right)\exp\left(\Delta G^{\ddagger}_{\text{flow}}/k_{\text{B}}T\right) \tag{11}$$

and $\tau$ the applied shear stress, $\tau_0 = k_{\text{B}}T/V_{\text{f}}$ the characteristic critical stress, $\eta_\infty \ll \eta_0$ the high-shear-limit viscosity.

Lubricating greases, which consist of base oil and thickening agent, provide a representative example. In such systems, $\eta_\infty$ corresponds to the viscosity of the base oil, while $V_{\text{f}}$ represents the free volume external to the solid thickener network. At low shear ($\tau/\tau_0 < 1$), the three-dimensional thickener network remains largely intact, providing mechanical support, yielding $\eta \approx \eta_0$. As the applied stress enters the shear-thinning regime, progressive disruption of the network structure becomes dominant, producing exponential shear-thinning. At sufficiently high shear rates, the network is fully disintegrated, and $\eta \rightarrow \eta_\infty$.

We compared Eq. (10) with shear rheology data reported by Cousseau *et al.*[35] for non-soap-thickened greases. From the thickener loading fraction, the free volume is estimated as $V_{\text{f}} \approx 7 \times 10^{-5}$ $\mu\text{m}^3$ (ref. [35]), which yields a characteristic stress $\tau_0 \approx 61.7$ Pa at $T = 313.15$ K. The theoretical prediction quantitatively reproduces the viscosity-stress relation in the shear-thinning regime, and reduces to the limiting relations $\eta_{\text{grease}} \approx \eta_0$ and $\eta_{\text{grease}} \approx \eta_{\text{base oil}}$ in the low-shear and high-shear limits, respectively (Fig. 4c). Unlike empirical models (Casson model[12] and Cross model[13]), shear-thinning emerges directly from microscopic considerations in the present model, with $V_{\text{f}}$ governing stress dependence. In systems with relatively loose structures ($\tau/\tau_0 > 1$), applied stress reduces the flow activation energy. This reduction can be quantified as $\Delta G^{\ddagger}_{\text{flow},x\pm} = \Delta G^{\ddagger}_{\text{flow}} \mp (\tau/\tau_0)k_{\text{B}}T$, resulting in shear-thinning. In highly dense systems ($\tau/\tau_0 \ll 1$), however, stress may induce local densification and structural jamming ($V_{\text{f}} \rightarrow 0$), manifesting macroscopically as shear thickening. Within this unified theoretical framework, both linear and nonlinear rheological behaviors emerge naturally without *ad hoc* constitutive assumptions. The model further extends to a broad class of shear-thinning materials, including hydrogels[36] and Xanthan gum solutions[37] (Fig. S1).

## D. Viscosity of mixtures

Existing formulas of mixture viscosity predominantly rely on mixing rules constructed from weighted averages of pure-component viscosities, including linear, logarithmic, and semi-empirical forms such as the Grunberg-Nissan[15] and McAllister[16] models. Despite their practical utility, these approaches employ fitting parameters with limited physical interpretability, which restricts their accuracy and transferability in non-ideal systems where strong intermolecular interactions and volumetric effects are significant. The breakdown of such models stems from the non-ideal mixing of the underlying thermodynamic and structural quantities. To explicitly capture this non-ideality, we introduce an excess term defined as

$$Q_{\text{E}} = Q_{\text{mix}} - \sum_{i}^{n} x_i Q_i = \sum_{i}^{n}\sum_{j>i}^{n} Q^{0}_{\text{E},ij} x_i x_j^{n_{ij}} \tag{12}$$

where $Q_{\text{mix}}$ is the mixing term, $x_i$ and $Q_i$ denote the mole fraction and the corresponding physical quantity of component $i$, respectively. The extremum of the binary excess term is $Q^{0}_{\text{E,max}} = Q^{0}_{\text{E},12}x_{1,0}(1 - x_{1,0})^{n_{12}}$, occurring at $x_{1,0} = (1+n_{12})^{-1}$. For quantities such as mass and close-packing volume, linear mixing holds ($Q^{0}_{\text{E},ij} = 0$). The mixture volume satisfies the constraint $V_{\text{mix}} = V_{\text{f,mix}} + V_{\text{p,mix}}$, linking free volume ($V_{\text{f,mix}}$) and packing volume ($V_{\text{p,mix}}$). Furthermore, the viscosity is governed by excess contributions to key activation quantities, including the excess volume $V_{\text{E}}$, excess flow activation enthalpy $\Delta H^{\ddagger}_{\text{flow,E}}$, and excess flow activation entropy $\Delta S^{\ddagger}_{\text{flow,E}}$, which encode the effects of intermolecular interactions and structural rearrangements.

In the dimethyl sulfoxide (DMSO,1)-water (2) binary system, the parameters in the excess volume expression are determined to be $n_{12} = 1$, $Q^{0}_{\text{E},ij} = -9.93 \times 10^{-29} m^3$ from the volumetric data[38-40](Fig. S2a). The complete miscibility of this system reflects the comparable magnitudes of cross- and self- interactions, leading to the linear mixing rule of the activation enthalpy. The parameters in the excess flow activation entropy expression are determined to be $n_{12} = 4$ and $Q^{0}_{\text{E},ij}/k_{\text{B}} = -18.44$ from the viscosity data[39,40], and the excess flow activation entropy shows a minimum at $x_1 = 0.2$. This indicates the breakdown of the water H-bond network and marks the formation of the DMSO $(H_2O)_{n*}$ cluster. At this composition, the solvation number of DMSO ($n^*$) reaches its maximum value of 4, consistent with MD simulations on DMSO $(H_2O)_{n^*}$ clusters ($n^* = 1 – 4$), which show the first solvation shell is saturated at $n^* = 4$[41], implying that nearly all water molecules are coordinated to DMSO as bound water. The minimum of $\Delta S^{\ddagger}_{\text{flow,E}}$ is achieved when the first solvation shell is fully saturated and the solvent is nearly entirely coordinated, enforcing both local and global constraints on molecular migration. (Supplementary S7 and Fig. S2b[28]). As shown in Fig.4d, these observations indicate that heteromolecular association constitutes a key microscopic origin of the non-ideal viscosity in the mixture by reshaping the H-bond network and modulating the activation entropy for flow. By encoding collective molecular characteristics into physically interpretable parameters that explicitly link to component properties, the present framework enables direct prediction of macroscopic viscosity from molecular-level descriptors, with substantially improved agreement with experiment compared to conventional mixing rules.

*Contact author: pengbo.ripp@sinopec.com; ouqi.ripp@sinopec.com

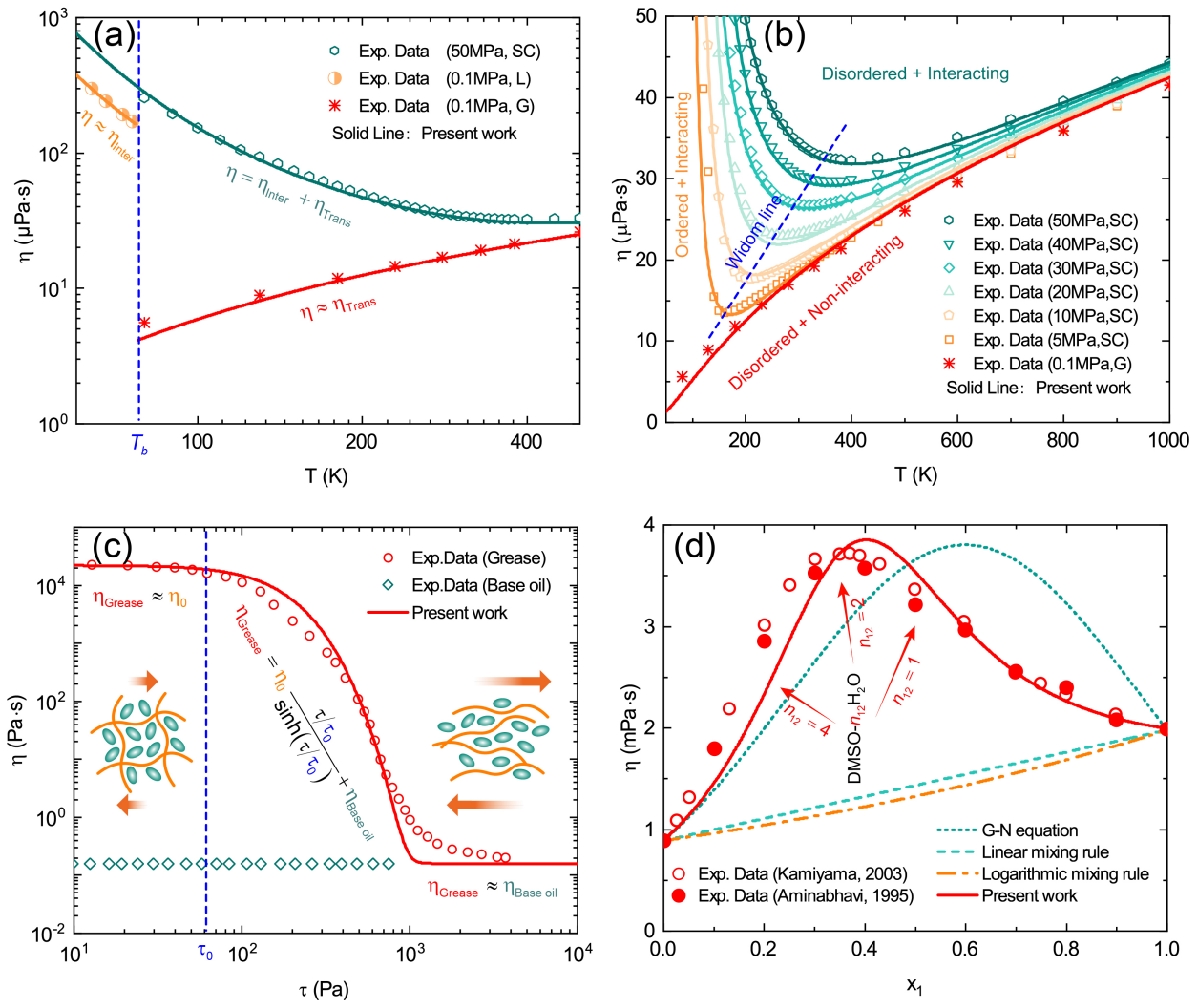

FIG. 4. (a) Viscosity-temperature behavior of $N_2$ in subcritical and supercritical states. At 0.1 MPa (subcritical), the gas (G)-liquid (L) transition induces a viscosity discontinuity; in the supercritical (SC) regime, viscosity evolves continuously and non-monotonically without a phase boundary. (b) Global viscosity evolution of $N_2$ over 78–1000 K and 0.1–50 MPa. In the disordered, interacting supercritical state, the viscosity of $N_2$ evolves continuously with temperature from ordered liquid-like behavior to non-interacting, gas-like behavior. Data from the NIST Standard Reference Database[33]. (c) Shear-thinning behavior of grease systems and corresponding theoretical predictions. High shear stress ($\tau/\tau_0 > 1$) induces collapse of the thickener network, resulting in a sharp decrease in viscosity with increasing shear stress. Data from ref.[35]. (d) Comparison of viscosity predictions for dimethyl sulfoxide (DMSO)-water mixtures at $T$ = 298.15 K. The viscosity of the mixture reaches a maximum at compositions where DMSO-water clusters are dominant. Data from ref. [39,40].

# IV. CONCLUSIONS

In this work, we have developed a unified theoretical framework of viscosity within a single microscopic dynamical framework. The dual physical origins of viscous resistance have been revealed, i.e., thermal-motion-driven interfacial momentum transport and migration barriers regulated by intermolecular interactions. These mechanisms, long treated separately, are shown to jointly determine viscosity across gases, liquids, supercritical fluids, and solids undergoing diffusion creep. The resulting expression naturally unifies several classical formulations, including the Chapman-Enskog theory[6,7] for gases, the Andrade equation[8,9] for liquids, and the Dorn equation[10] for solids, as asymptotic regimes of a single governing equation. Within this framework, diverse phenomena that previously required distinct theoretical treatments, such as non-monotonic viscosity-temperature behavior in supercritical fluids, shear-thinning in non-Newtonian systems, and nonlinear mixture effects, follow rationally from the same microscopic principles. Importantly, the introduction of coarse-grained parameters with well-defined physical bounds provides a route to quantifying the H-bond network rearrangement and rotational-entropy contributions. Extension to dislocation-mediated creep requires establishing a quantitative relation between real defect populations and the effective migration barriers introduced here.

# ACKNOWLEDGMENTS

This work was supported by research grants from the National Natural Science Foundation of China (grant number 22573124), China Petroleum & Chemical Corp (funding number 124014), and Beijing Municipal Science & Technology Commission (grant number Z251100007525011).

*Data availability*—Data and Supplemental Material are available at Ref.[28].

*Contact author: pengbo.ripp@sinopec.com; ouqi.ripp@sinopec.com

*Contact author: pengbo.ripp@sinopec.com; ouqi.ripp@sinopec.com

---

## End Matter

*Appendix: Classical viscosity models as asymptotic limits*—The dilute-gas limit yields the Chapman–Enskog model, with the first-order collision-integral correction giving the Sutherland form; finite-density corrections recover the Enskog model. In the interaction-dominated limit, the framework reduces to the Andrade relation for liquids and the Dorn relation for diffusion creep in solids ($b=1$).

TABLE I. Classical viscosity models as asymptotic limits of present work.

| State | Model | Expression | Asymptotic condition |
| --- | --- | --- | --- |
| Gas | Chapman–Enskog[6,7] | $\eta \sim \frac{\sqrt{mk_{\mathrm{B}}T}}{d^2\Omega(T^*)}$ | $\Delta G_{\mathrm{flow}}^{\ddagger} \ll k_{\mathrm{B}}T$<br>$V \ll V_{\mathrm{f,eff}}$ |
| Gas | Sutherland[34] | $\eta \sim \frac{T^{3/2}}{T+S}$ | Same as above with first-order correction to collision integral |
| Dense gas | Enskog[7] | $\eta \sim \eta_0(1 + B\rho + \cdots)$ | Moderate density, still<br>$\Delta G_{\mathrm{flow}}^{\ddagger} \ll k_{\mathrm{B}}T$ |
| Liquid | Andrade[8,9] | $\eta \sim \exp(\Delta G/k_{\mathrm{B}}T)$ | $\Delta G_{\mathrm{flow}}^{\ddagger} \gg k_{\mathrm{B}}T$<br>$V \gg V_{\mathrm{f,eff}}$ |
| Solid | Dorn[10] | $\eta_{\mathrm{eff}} \sim \sigma^{1-b}\exp(\Delta G/k_{\mathrm{B}}T)$ | Same as above in diffusion creep ($b = 1$) |

*Contact author: pengbo.ripp@sinopec.com; ouqi.ripp@sinopec.com

**Supplementary information (SI)**

# A Unified Framework for Viscosity from Dual Molecular Mechanisms

Songjie Zheng[1], Bo Peng[1,2,*], Qi Ou[1,2,*]

[1]Basic Research Department, SINOPEC Research Institute of Petroleum Processing Co., Ltd., Beijing 100083, People’s Republic of China

[2]State Key Laboratory of Petroleum Molecular & Process Engineering，SINOPEC Research Institute of Petroleum Processing Co., Ltd., Beijing 100083, People’s Republic of China

*** Correspondence: pengbo.ripp@sinopec.com; ouqi.ripp@sinopec.com**

# Contents

## S1: Mechanical balance within the framework of the Reynolds transport theorem

Within the Reynolds transport framework, momentum conservation is expressed in integral form as

$$\frac{\mathrm{D}}{\mathrm{D}t}\int_{V(t)} \rho\mathbf{u}dV = \int_{V(t)}\left[\frac{\partial(\rho\mathbf{u})}{\partial t} + \nabla\cdot(\rho\mathbf{u}\otimes\mathbf{u})\right]dV \tag{S1}$$

here, $V(t)$, $\rho$ and $\mathbf{u}$ are the volume of the control body, fluid density, and velocity field. Newton's Second Law then gives that the rate of change of momentum within the system equals the total external force, thus,

$$\frac{\mathrm{D}}{\mathrm{D}t}\int_{V(t)} \rho\mathbf{u}dV = \underbrace{\int_{V(t)} \rho\boldsymbol{f}dV}_{\text{body force}} + \underbrace{\int_{\partial V(t)} \boldsymbol{\sigma}\cdot\mathbf{n}dS}_{\text{surface force}} \tag{S2}$$

where $\boldsymbol{f}$ denotes the body force per unit mass, $\boldsymbol{\sigma}$ the stress tensor and $\mathbf{n}$ the outward normal vector on the control surface. The stress tensor can be decomposed into hydrostatic and deviatoric contributions,

$$\begin{aligned}\boldsymbol{\sigma} &= -p\mathbf{I} + \boldsymbol{\tau} \\ &= -p\mathbf{I} + \eta\left[\nabla\mathbf{u} + (\nabla\mathbf{u})^T\right] + \zeta(\nabla\cdot\mathbf{u})\mathbf{I}\end{aligned} \tag{S3}$$

where $p$ is the static pressure, $\mathbf{I}$ the identity tensor, $\boldsymbol{\tau}$ the deviatoric stress tensor, $\eta$ the dynamic viscosity and $\zeta$ the bulk viscosity. Combining equations (S1) to (S3) and applying the Gauss’s divergence theorem transforms the surface integrals into volume integrals, giving

$$\begin{aligned}&\int_{V(t)}(\rho\boldsymbol{f} - \nabla\cdot p\mathbf{I})dV + \int_{\partial V(t)}\left\{\eta\left[\nabla\mathbf{u} + (\nabla\mathbf{u})^T\right] + \zeta(\nabla\cdot\mathbf{u})\mathbf{I}\right\}\cdot\mathbf{n}dS \\ &= \int_{V(t)}\frac{\partial(\rho\mathbf{u})}{\partial t}dV + \int_{\partial V(t)}\rho\mathbf{u}(\mathbf{u}\cdot\mathbf{n})dS\end{aligned} \tag{S4}$$

The pressure gradient balances the body force under hydrostatic equilibrium ($\rho\boldsymbol{f} - \nabla\cdot p\mathbf{I} = 0$), neglecting compressibility ($\nabla\cdot\mathbf{u} = 0$), equation (S4) simplifies to

$$\int_{\partial V(t)}\boldsymbol{\tau}dS = \underbrace{\int_{V(t)}\frac{\partial(\rho\mathbf{u})}{\partial t}dV}_{\text{interaction}} + \underbrace{\int_{\partial V(t)}\rho\mathbf{u}(\mathbf{u}\cdot\mathbf{n})dS}_{\text{transport}} \tag{S5}$$

## S2: Interaction-mediated viscosity contribution

At equilibrium, molecular thermal motion is statistically symmetric. Applied shear stress renders the migration energy landscape asymmetric, biasing molecular motion along the shear and generating a velocity difference $\Delta u_x$ across a plane normal to the flow, expressed via the thermal attempt frequency $\nu_0$ and migration amplitude

$$\Delta u_x = \nu_0 \cdot \left( l_{x+} + l_{x-} \right) \tag{S6}$$

where $l_{x+}$ and $l_{x-}$ are the molecular displacements along the positive and negative $x$-directions per thermal cycle, determined by the mean free path $\lambda$ and the migration energy barriers $\Delta G_{x\pm}^{\ddagger}$

$$l_{x\pm} = \pm \frac{\lambda}{2} \exp\left( -\frac{\Delta G_{x\pm}^{\ddagger}}{k_{\mathrm{B}}T} \right) \tag{S7}$$

In an isotropic system without shear, migration barriers are symmetric, $\Delta G_{x+}^{\ddagger} = \Delta G_{x-}^{\ddagger} = \Delta G_{\mathrm{flow}}^{\ddagger}$, as shown in Fig. 1b of the main text, with $\Delta G_{\mathrm{flow}}^{\ddagger}$ denotes the zero-shear activation barrier, interpreted as the flow activation energy. Consequently, one has $l_{x+} + l_{x-} = 0$ and $\Delta u_x = 0$, which is consistent with equilibrium statistical fluctuations. Applying interfacial shear stress $\tau_{\mathrm{inter}}$ breaks this symmetry by lowering the forward barrier and raising the reverse as shown in Fig. 1c of the main text. Within the Eyring’s theory[1], the barrier heights under shear are given by

$$\Delta G_{x\pm}^{\ddagger} = \Delta G_{\mathrm{flow}}^{\ddagger} \mp \tau_{\mathrm{inter}} V_{\mathrm{f}} \tag{S8}$$

where $V_{\mathrm{f}}$ denotes the free volume, characterizing the local structural looseness of molecular packing. Substituting equations (S7) and (S8) into equation (S6) yields the longitudinal velocity difference arising from asymmetric migration barriers. The corresponding velocity gradient across adjacent layers is

$$\frac{\mathrm{d}u_x}{\mathrm{d}y} = \nu_0 \sinh\left( \frac{\tau_{\mathrm{inter}} V_{\mathrm{f}}}{k_{\mathrm{B}}T} \right) \exp\left( -\frac{\Delta G_{\mathrm{flow}}^{\ddagger}}{k_{\mathrm{B}}T} \right) \tag{S9}$$

From equation (S9), the interaction-mediated contribution to the dynamic viscosity is obtained via

$$\begin{aligned} \eta_{\mathrm{inter}} &= \frac{\tau_{\mathrm{inter}}}{\mathrm{d}u_x/\mathrm{d}y} \\ &= \frac{\tau_{\mathrm{inter}}}{\nu_0 \sinh\left( \tau_{\mathrm{inter}} V_{\mathrm{f}}/k_{\mathrm{B}}T \right)} \exp\left( \frac{\Delta G_{\mathrm{flow}}^{\ddagger}}{k_{\mathrm{B}}T} \right) \end{aligned} \tag{S10}$$

## S3: Momentum transport-induced contribution to viscosity

The second term on the right-hand side of equation (S5) indicates that interfacial momentum transport contributes to shear stress. The associated shear stress can be expressed as

$$\tau_{\text{trans}} = \left(nu_y\right)\cdot\left(m\Delta u_x\right) = J_y \cdot \Delta p_x \tag{S11}$$

where $n$ is the molecular number density, $m$ the molecular mass, and $u_y$ the molecular thermal velocity component perpendicular to the shear direction. The terms $nu_y$ gives the molecular flux $J_y$ crossing the interface, and $\Delta u_x$ denotes the macroscopic velocity difference between adjacent flow layers along the shear direction and corresponds to the molecular momentum difference $\Delta p_x$ carried by migrating molecules as shown in Fig. 1d of the main text. According to the Maxwell-Boltzmann distribution, the fluxes crossing the interface from the lower and upper regions are

$$J_{y\pm} = \pm\frac{n}{4}\sqrt{\frac{8k_{\text{B}}T}{\pi m}} \tag{S12}$$

The momentum changes imparted to the control body by each molecule crossing the interface, denoted as $\Delta p_{x,y\pm}$, can be expressed in terms of the macroscopic velocity gradient

$$\Delta p_{x,y\pm} = \pm\left( mu_x\Big|_{y=y_0+\frac{\lambda}{2}} - mu_x\Big|_{y=y_0-\frac{\lambda}{2}} \right) \approx \pm m\lambda\frac{\mathrm{d}u_x}{\mathrm{d}y} \tag{S13}$$

The molecular fluxes $J_{y+}$ and $J_{y-}$ are equal in magnitude but opposite in direction, and the same holds for $\Delta p_{x,y+}$ and $\Delta p_{x,y-}$. Within the hard-sphere approximation, and noting that the relationship between molecular mean free path $\lambda$ and molecular diameter $d$ satisfied $\lambda = \sqrt{2}n\pi d^2$, the momentum-transport contribution to the dynamic viscosity is given by

$$\eta_{\text{trans, HS}} = \frac{\tau_{\text{trans}}}{\mathrm{d}u_x/\mathrm{d}y} = \frac{2J_{y+}\Delta p_{x,y+}}{\mathrm{d}u_x/\mathrm{d}y} = \frac{\sqrt{mk_{\text{B}}T}}{\pi^{3/2}d^2} \tag{S14}$$

In real fluids, collisions deviate from idealized hard-sphere encounters and require averaging over interactions (e.g., van der Waals and Coulomb interactions) neglected in the hard-sphere model. Incorporating the collision-integral correction of Neufeld *et al.* [2,3] yields

$$\eta_{\text{trans}} = \frac{\eta_{\text{trans, HS}}}{\Omega^{(2,2)*}} \tag{S15}$$

where $\Omega^{(2,2)*}$ is the reduced second-order collision integral. Finally, by coupling the intermolecular-interaction contribution and the momentum-transport contribution described in equations(S10), (S14) and (S15), the dynamic viscosity can be expressed in the general form

$$\eta = \eta_{\text{inter}} + \eta_{\text{trans}} = \frac{\tau_{\text{inter}}}{\nu_0 \sinh\left(\tau_{\text{inter}} V_f / k_{\text{B}} T\right)} \exp\left(\frac{\Delta G_{\text{flow}}^{\ddagger}}{k_{\text{B}} T}\right) + \frac{\sqrt{m k_{\text{B}} T}}{\pi^{3/2} d^2 \Omega^{(2,2)*}} \tag{S16}$$

## S4: Reduced second-order collision integral

For the Lennard–Jones (12–6) potential, an accurate empirical correlation for $\Omega^{(2,2)*}$ was proposed by Neufeld *et al.* [2,3] as a function of the reduced temperature $T^* = k_{\mathrm{B}}T/\varepsilon$

$$\Omega^{(2,2)*} = \frac{1.16145}{T^{*0.14874}} + \frac{0.52487}{\exp\left(0.7732T^*\right)} + \frac{2.16178}{\exp\left(2.43787T^*\right)} \tag{S17}$$

where $\varepsilon$ denotes the potential well depth.

## S5: Flow activation enthalpy

The flow activation energy $\Delta G^{\ddagger}_{\text{flow}}$ in equation (S16) defines the free-energy barrier for molecular migration to neighboring sites, enabling macroscopic flow[1,4]. It satisfies $\Delta G^{\ddagger}_{\text{flow}} = \Delta H^{\ddagger}_{\text{flow}} - T\Delta S^{\ddagger}_{\text{flow}}$, where the enthalpy $\Delta H^{\ddagger}_{\text{flow}}$ reflects the energetic cost of migration from intermolecular interactions, including dispersive, hydrogen-bonding, and polar contributions[5]. Treating flow motion as one-dimensional activated migration along the shear direction, we obtain

$$\Delta H^{\ddagger}_{\text{flow}} = -\frac{1}{3N}\left[\left(1+2\alpha_d\right)\sum_{i=1}^{N}\sum_{j=i+1}^{N}U_{ij}^{d}+\left(1+2\alpha_h\right)\sum_{i=1}^{N}\sum_{j=i+1}^{N}U_{ij}^{h}+\left(1+2\alpha_p\right)\sum_{i=1}^{N}\sum_{j=i+1}^{N}U_{ij}^{p}\right] \quad \text{(S18)}$$

here $N$ is the total number of molecules, and $U_{ij}^{\text{d}}$、$U_{ij}^{\text{h}}$、$U_{ij}^{\text{p}}$ are the dispersive, H-bond and polar interaction potentials between molecules $i$ and $j$, respectively. The coefficient $\alpha$ quantifies the fraction of network rearrangement during flow activation. Dispersive interactions are statistically isotropic; consequently, the interaction network undergoes negligible rearrangement under shear, corresponding to $\alpha_{\text{d}} = 0$, whereas directional H-bond and polar interactions undergo partial rearrangement, such that $0 < \alpha < 100\%$.

## S6: Flow activation entropy

The activation entropy $\Delta S_{\text{flow}}^{\ddagger}$ reflects the entropic penalty associated with molecular migration and shares the same physical origin as the entropy of vaporization, $\Delta S_{\text{vap}}$, with the sole difference being the spatial dimensionality of the released degrees of freedom[6]. Evaporation allows molecules to explore a three-dimensional configurational space, whereas flow activation involves transient motion along the shear direction while other directions remain constrained[7]. Here, we establish its relation to the entropy of vaporization from a statistical-mechanical perspective by considering the release of translational, configurational, and rotational degrees of freedom.

For a system in equilibrium, the entropy is determined by the accessible microscopic states,

$$S = k_{\text{B}} \ln \Omega \tag{S19}$$

Where $\Omega$ denotes the numbers of accessible states. Therefore, the entropy difference between two molecular states can be expressed as

$$\Delta S = k_{\text{B}} \ln \frac{\Omega_2}{\Omega_1} \tag{S20}$$

The vaporization process corresponds to the complete release of molecular degrees of freedom. Thus,

$$\Delta S_{\text{vap}} = k_{\text{B}} \ln \frac{\Omega_{\text{gas}}}{\Omega_{\text{liq}}} \tag{S21}$$

where $\Omega_{\text{gas}}$ and $\Omega_{\text{liq}}$ represent the numbers of accessible states in the gas and liquid phases, respectively.

During flow activation, however, molecules do not fully escape from the condensed phase. Instead, a transient activated state is formed, in which only the degrees of freedom associated with molecular migration are partially released. The partition function can therefore be decomposed into independent directional contributions:

$$\Omega = \Omega_x \Omega_y \Omega_z \tag{S22}$$

For vaporization, molecular freedom is released in all three spatial directions,

$$\Omega_{\text{gas}} = \Omega_{x,\text{gas}} \Omega_{y,\text{gas}} \Omega_{z,\text{gas}} \tag{S23}$$

In contrast, flow activation involves migration predominantly along the shear direction, while the transverse molecular constraints remain similar to those in the liquid state:

$$\Omega_{\text{flow}}^{\ddagger} = \Omega_x^{\ddagger} \Omega_{y,\text{liq}} \Omega_{z,\text{liq}} \tag{S24}$$

Consequently,

$$\Delta S_{\text{flow}}^{\ddagger} = k_{\text{B}} \ln \frac{\Omega_x^{\ddagger}}{\Omega_{x,\text{liq}}} \tag{S25}$$

The remaining task is to determine the configurational partition function of the activated state $\Omega_x^{\ddagger}$. The activated state represents an intermediate molecular configuration between the liquid-like and gas-like limits. Since the Helmholtz free energy is the thermodynamic potential governing equilibrium configurations, the free energy of the activated state can be expressed as a continuous interpolation between the two limiting states,

$$F_x^{\ddagger} = (1-\delta) F_{x,\text{liq}} + \delta F_{x,\text{gas}} \tag{S26}$$

where $\delta$ represents the fraction of freedom released during flow activation.

Using $F = -k_{\text{B}} T \ln Z$, where $Z$ denotes the configurational partition function, equation(S26) gives

$$-k_{\text{B}} T \ln Z_x^{\ddagger} = -(1-\delta) k_{\text{B}} T \ln Z_{x,\text{liq}} - \delta k_{\text{B}} T \ln Z_{x,\text{gas}} \tag{S27}$$

and therefore,

$$Z_x^{\ddagger} = Z_{x,\text{liq}}^{1-\delta} Z_{x,\text{gas}}^{\delta} \tag{S28}$$

We focus here on the state contribution and assume that the accessible states have approximately comparable energies. Their Boltzmann weights are therefore approximately uniform, giving $Z \propto \Omega$, equation (S28) then yields

$$\Omega_x^{\ddagger} = \Omega_{x,\text{liq}}^{1-\delta} \Omega_{x,\text{gas}}^{\delta} \tag{S29}$$

Substituting equation(S28) into equation(S25),

$$\Delta S_{\text{flow}}^{\ddagger} = \delta k_{\text{B}} \ln \frac{\Omega_{x,\text{gas}}}{\Omega_{x,\text{liq}}} \tag{S30}$$

Because vaporization releases three translational configurational degrees of freedom,

$$\Delta S_{\text{vap}} = 3 k_{\text{B}} \ln \frac{\Omega_{x,\text{gas}}}{\Omega_{x,\text{liq}}} \tag{S31}$$

yielding

$$\Delta S_{\text{flow}}^{\ddagger} = \frac{\delta}{3} \Delta S_{\text{vap}} \tag{S32}$$

where the factor 1/3 originates from the dimensional difference between one-dimensional molecular migration during flow activation and three-dimensional molecular liberation during vaporization.

The release factor $\delta$ depends on the molecular geometry because molecular anisotropy determines the accessibility of migration pathways. The evolution of the released configurational fraction follows a saturation behavior,

$$\frac{\mathrm{d}\delta}{\mathrm{d}AR^{*}} = \frac{1-\delta}{AR_{0}^{*}} \tag{S33}$$

where $AR^{*}$ is the molecular aspect ratio and $AR_{0}^{*}$ characterizes the characteristic length scale for configurational release. Integration gives

$$\delta = 1 - \exp\left(-\frac{AR^{*}}{AR_{0}^{*}}\right) \tag{S34}$$

which provides the microscopic origin of the molecular-shape dependence. For nearly spherical molecules, resulting in $\delta \rightarrow 0$. For elongated molecules, additional conformational pathways become accessible, $\delta \rightarrow 1$. Combining equations (S32) and (S34), the proportionality between $\Delta S_{\text{flow}}^{\ddagger}$ and $\Delta S_{\text{vap}}$ satisfies

$$\xi = \frac{\Delta S_{\text{flow}}^{\ddagger}}{\Delta S_{\text{vap}}} = \frac{1}{3}\left[1 - \exp\left(-\frac{AR^{*}}{AR_{0}^{*}}\right)\right] \tag{S35}$$

Equation (S35) accounts only for translational and configurational entropy. In H-bonded systems, the directional, short-range nature of these interactions requires releasing one rotational degree of freedom during flow activation. The resulting rotational contribution, $\Delta S_{\text{flow,rot}}^{\ddagger}$, is approximately one-third of the rotational entropy of vaporization. Incorporating this yields the generalized relation

$$\xi(\theta) = \frac{\Delta S_{\text{flow, trans}}^{\ddagger} + \Delta S_{\text{flow, rot}}^{\ddagger} + \Delta S_{\text{flow, conf}}^{\ddagger}}{\Delta S_{\text{vap, trans}} + \Delta S_{\text{vap, rot}} + \Delta S_{\text{vap, conf}}} = \frac{1-(1-\theta)\exp\left(-AR^{*}/AR_{0}^{*}\right)}{3} \tag{S36}$$

here, $\theta = \Delta S_{\text{vap,rot}}/\Delta S_{\text{vap}} \times 100\%$, is the fraction of rotational entropy within the vaporization entropy, which increases with H-bond network density.

From this homology between vaporization and flow activation entropies, we obtain

$$\Delta S_{\text{flow}}^{\ddagger} = \xi(\theta) \cdot \Delta S_{\text{vap}} = \xi(\theta) \cdot \frac{\Delta H_{\text{vap}}}{T_{\text{b}}} \tag{S37}$$

where $\Delta H_{\text{vap}}$ and $T_{\text{b}}$ are the vaporization enthalpy and the boiling point. The flow activation energy becomes

$$\Delta G_{\text{flow}}^{\ddagger} = \Delta H_{\text{flow}}^{\ddagger}(\alpha, U) - \xi(\theta) \cdot \frac{T}{T_{\text{b}}} \Delta H_{\text{vap}} \tag{S38}$$

Where $\Delta H_{\text{vap}} \approx U_{\text{coh}}$ represents the cohesive energy of the system in low pressure. For weakly polar systems, equation (S18) gives $\Delta H_{\text{flow}}^{\ddagger} \approx U_{\text{coh}}/3$, leading to

$$\Delta G_{\text{flow}}^{\ddagger} \approx U_{\text{coh}} \left[ \frac{1}{3} - \xi(\theta) \cdot \frac{T}{T_{\text{b}}} \right] \tag{S39}$$

# S7: Necessary Conditions for the Extremum of Excess Flow Activation Entropy in DMSO–Water Mixtures

In the DMSO–water system, the excess flow activation entropy $\Delta S^{\ddagger}_{\text{flow, E}}$ exhibits a distinct minimum at $x_{\text{DMSO}} \approx 0.2$. This composition corresponds to a state of maximal structural constraint during molecular migration. We show that the emergence of this extremum requires the simultaneous fulfillment of two necessary microscopic conditions: (i) saturation of the first solvation shell and (ii) near-complete coordination of solvent molecules (i.e., vanishing fraction of free solvent).

## S7.1 Solvation shell saturation: $n^* = n^*_{\max}$

Molecular simulations of DMSO $(H_2O)_{n^*}$ clusters indicate that the first solvation shell saturates at $n^*_{\max} = 4$[8]. At this point, each DMSO molecule is fully coordinated by water via directional (H-bond/dipolar) interactions, forming a locally maximized coordination polyhedron.

Define the normalized shell occupancy:

$$\Theta = \frac{n^*}{n^*_{\max}} \in [0,1] \tag{S40}$$

Shell saturation corresponds to $\Theta \rightarrow 1$.

Saturation suppresses local configurational degeneracy by constraining rotational and translational degrees of freedom within the first shell. In the present framework, where $\Delta S^{\ddagger}_{\text{flow}}$ quantifies the number of accessible microstates during activated migration, $\Theta \rightarrow 1$ imposes an upper bound on entropy by reducing the multiplicity of rearrangement pathways.

## S7.2 Complete coordination: vanishing free-solvent fraction

Introduce the free-solvent fraction:

$$\phi_{\text{free}} = \frac{N^{\text{free}}_{\text{solvent}}}{N_{\text{solvent}}} \in [0,1] \tag{S41}$$

where “free” denotes molecules not participating in the solvation shell of any solute. Complete coordination corresponds to $\phi_{\text{free}} \rightarrow 0$, i.e., nearly all water molecules are bound within DMSO-centered coordination structures.

Free solvent molecules act as high-entropy carriers and provide low-barrier channels for momentum transport. Their elimination forces transport to proceed via cooperative rearrangement of bound clusters, reducing the number of independent transition pathways. These further decreases $\Delta S^{\ddagger}_{\text{flow}}$.

## S7.3 Joint necessity and extremum condition

The extremum in $\Delta S^{\ddagger}_{\text{flow, E}}$ requires both conditions to be satisfied:

$$\begin{cases} \Theta \rightarrow 1 \\ \varphi_{\text{free}} \rightarrow 0 \end{cases} \tag{S42}$$

Only in this joint limit does the system reach a state of maximal structural ordering and minimal configurational freedom during activated flow.

Noting that each condition alone is insufficient

- $\Theta \rightarrow 1$ with $\phi_{\text{free}} > 0$: Excess (free) water outside the first shell restores configurational freedom, preventing the entropy from reaching a minimum.
- $\phi_{\text{free}} > 0$ with $\Theta < 1$: Undersaturated shells retain internal degrees of freedom (vacancies within the coordination shell), allowing local rearrangements and maintaining higher entropy.

Thus, shell saturation enforces local constraint, while complete coordination enforces global constraint; only their concurrence minimizes the entropy of activated migration. For associating mixtures with well-defined coordination shells, an extremum in $\Delta S^{\ddagger}_{\text{flow, E}}$ is expected near compositions satisfying $\Theta \approx 1$ and $\phi_{\text{free}} \approx 0$. This provides a computable criterion using coordination number distributions (from MD) and speciation analysis (bound vs free fractions), enabling prediction of non-ideal viscosity extrema beyond DMSO–water systems.

# S8: Supplementary figures

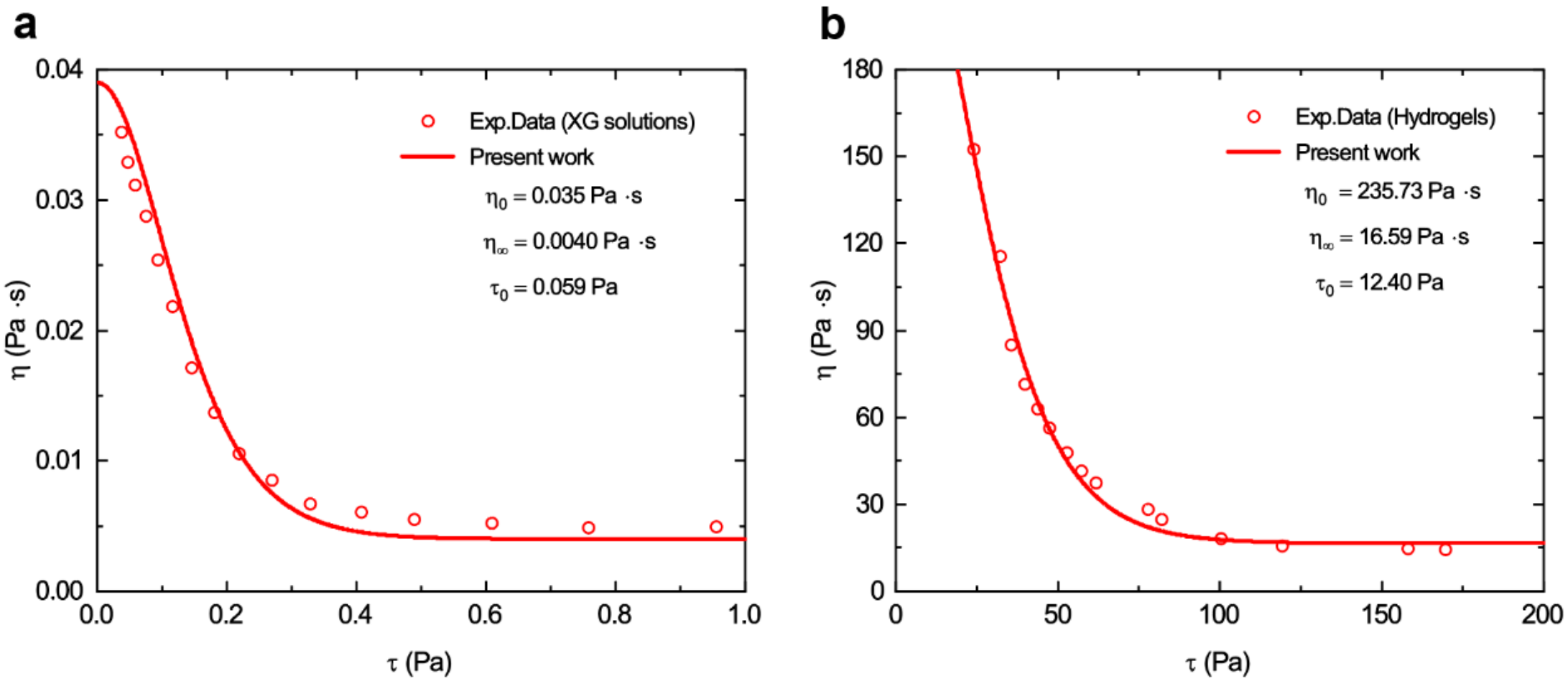

**Fig. S1. Shear-thinning behavior and theoretical descriptions.**

Present work (solid lines) vs. shear-thinning data (red circles) for xanthan gum solutions **a** and hydrogels **b**. Data from ref. [9,10]

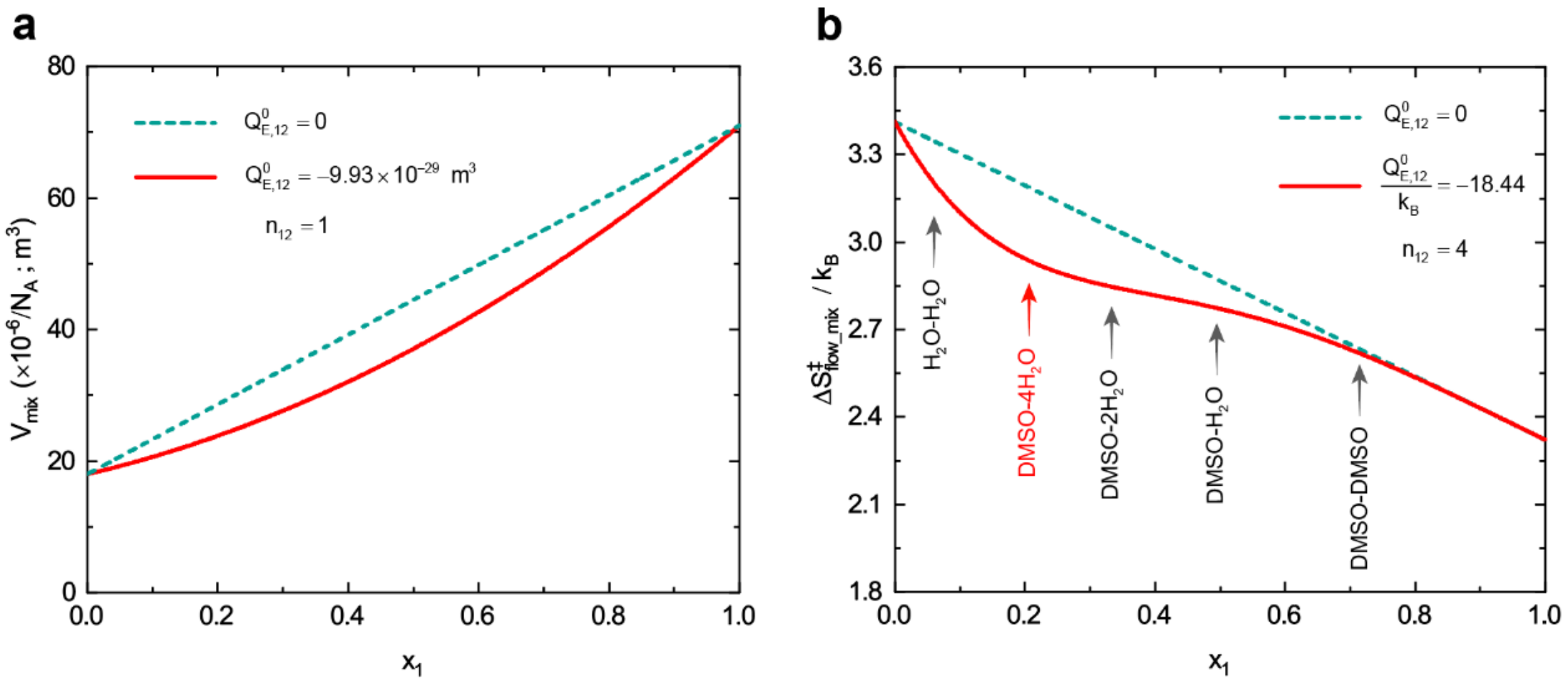

**Fig. S2. Nonlinear mixing of basic physical quantities in the DMSO-water system.**
Mixing volume **a**, and Mixing flow activation entropy **b** varies continuously over the full composition range, from a DMSO molar fraction ($x_1$) of 0 to 1. The excess flow activation entropy is minimized at $n^* = 4$, where the DMSO solvation number reaches its maximum.

# S9: References